\documentclass[10pt,letterpaper,conference]{IEEEtran}
\IEEEoverridecommandlockouts
\usepackage{amsmath,amssymb,amsfonts}
\usepackage{gensymb}
\usepackage{array}
\usepackage{algorithmic}
\usepackage{graphicx}
\usepackage{textcomp}
\usepackage{xcolor}
\usepackage{xspace}
\usepackage{enumitem}
\usepackage{url}
\usepackage{breakurl}
\usepackage{caption}
\usepackage{subcaption}
\usepackage{multirow}
\usepackage[normalem]{ulem}
\usepackage[numbers,sort&compress]{natbib}
\usepackage[linesnumbered,ruled,lined,boxed]{algorithm2e}
\graphicspath{{figures/}}
\SetKwInput{KwInput}{Input}                
\SetKwInput{KwOutput}{Output}              

\newcolumntype{L}[1]{>{\raggedright\let\newline\\\arraybackslash\hspace{0pt}}m{#1}}
\newcolumntype{C}[1]{>{\centering\let\newline\\\arraybackslash\hspace{0pt}}m{#1}}
\newcolumntype{R}[1]{>{\raggedleft\let\newline\\\arraybackslash\hspace{0pt}}m{#1}}

\newcommand{\smallsection}[1]{\vspace{0em}\noindent\textbf{#1}}

\newcommand{\vs}{\textit{vs.}\xspace}

\newcommand{\cln}{CBRS\xspace}
\newcommand{\att}{AT\&T\xspace}
\newcommand{\vzw}{Verizon\xspace}
\newcommand{\attandvzw}{AT\&T \& Verizon\xspace}

\usepackage{booktabs}
\newcommand{\uebs}{UE-to-BS\xspace}   
\definecolor{cbrs}{HTML}{0072B2}\definecolor{cband}{HTML}{E08A00}\definecolor{expdl}{HTML}{D7191C}\definecolor{expul}{HTML}{008A3E}
\newcommand{\swatch}[1]{{\color{#1}\rule[-0.5pt]{11pt}{6.5pt}}}
\newcommand{\tabnote}[1]{\par\vspace{3pt}{\footnotesize #1\par}}

\begin{document}

\title{Impact of Adjacent-Channel Interference Between Private 5G CBRS and Commercial 5G Networks}

\author{
\IEEEauthorblockN{
Joshua Roy Palathinkal\IEEEauthorrefmark{1},
Muhammad Iqbal Rochman\IEEEauthorrefmark{1},
Vanlin Sathya\IEEEauthorrefmark{2},
Mehmet Yavuz\IEEEauthorrefmark{2},
and Monisha Ghosh\IEEEauthorrefmark{1}}
\IEEEauthorblockA{
\IEEEauthorrefmark{1}University of Notre Dame,
\IEEEauthorrefmark{2}Celona, Inc.\\
Email: \IEEEauthorrefmark{1}\{jpalathi,mrochman,mghosh3\}@nd.edu, \IEEEauthorrefmark{2}\{vanlin,mehmet\}@celona.io}
}

\maketitle

\begin{abstract}
The Citizens Broadband Radio Service (CBRS) band borders commercial 5G carriers on both sides with no guard band, and the power limit for C-band phones was recently doubled, yet field evidence on how these networks affect each other is scarce. In this work, we measure the effects of adjacent-channel interference between a private standalone 5G CBRS network and live commercial networks in the C-band and 3.45~GHz band. With misaligned time-division duplex (TDD) slot patterns, a C-band phone touching a CBRS phone reduced CBRS downlink throughput from 105 to 9~Mbps, 8\% of its baseline, although only 29\% of the downlink symbols overlapped. Layer-3 radio resource control (RRC) logs reveal interference mitigation choices implemented on both networks that suggest why the loss exceeded the overlap. To avoid this loss, we aligned the TDD patterns, after which both networks retained at least 95\% of their throughput. However, alignment exposed a cell-edge CBRS phone to uplink interference from a C-band phone 20~m from the CBRS base station, which reduced its uplink throughput to 16\% of its baseline. A link budget estimates that this loss could occur within about 35~m of the base station, and within about 70~m at the newly doubled power limit. Measurements further revealed that a CBRS carrier at the 3550~MHz band edge lost about 10~dB of coverage compared with a carrier away from the edge, in both dense and sparse user conditions. As more mid-band spectrum is opened for TDD use, we hope that these results can inform power limits and deployment practices for coexistence between adjacent bands without guard band protections.
\end{abstract}

\begin{IEEEkeywords}
Adjacent-channel interference, C-band, CBRS, coexistence, field measurements, TDD synchronization
\end{IEEEkeywords}

\section{Introduction}
The Citizens Broadband Radio Service (CBRS) band at 3550--3700~MHz is widely used for private networks in the United States. It lies between two bands where U.S. operators have already deployed commercial 5G, the 3.45~GHz band (3450--3550~MHz) and the C-band (3700--3980~MHz), with no guard band at either edge. All three bands use time-division duplex (TDD), but their needs can differ: a private network may need more uplink slots, for example for cameras, sensors and machines, while a commercial network typically favors downlink slots. These needs lead neighboring networks to use either misaligned or aligned TDD patterns, and in both cases the activity of one network in a slot can interfere with the activity of the other.

Several recent developments make this problem timely. In July 2026, the Federal Communications Commission (FCC) raised the limit for mobile devices in the lower C-band from 1~W to 2~W equivalent isotropically radiated power (EIRP)~\cite{fcc2646}, and a petition asks for the same in the 3.45~GHz band~\cite{petition}. The same order opens a further 160~MHz (3980--4140~MHz) for auction as contiguous TDD spectrum in adjacent 20~MHz blocks. Prior analyses and measurements (referred to in \S\ref{sec:related}) indicate that unsynchronized networks in adjacent bands can degrade each other, but there is little field evidence from live standalone 5G networks that operate side by side without a guard band.

To provide this evidence, we use a private standalone 5G network in the CBRS band on our university campus. We control its base station (CBSD), which is 1002~m from a live C-band macro site and 429~m from a live 3.45~GHz cell. Between August and December 2026, we measured both networks as victims, logged physical-layer (PHY) metrics and layer-3 radio resource control (RRC) signaling, and walked the site on a football game day and on a non-game day. We study three cases:

\begin{itemize}
\item \textbf{Between adjacent phones:} We compare aligned and misaligned TDD patterns (\S\ref{sec:collapse}) and use RRC logs to study why the loss exceeds the overlap between the patterns (\S\ref{sec:blind}). We then vary the distance, the transmit power and the guard band (\S\ref{sec:reach}).
\item \textbf{At the \cln base station:} We test whether a C-band phone close to the CBSD harms the uplink of a \cln phone at the cell edge, and use a link budget to estimate the distances at which this happens (\S\ref{sec:bs}).
\item \textbf{At the 3550~MHz edge:} We walk the site with and without a game-day crowd, and compare the coverage of a \cln carrier at the band edge with one far from it (\S\ref{sec:field}).
\end{itemize}

The paper reviews the background in \S\ref{sec:related}, describes the setup in \S\ref{sec:setup}, discusses implications and limitations in \S\ref{sec:disc}, and concludes in \S\ref{sec:concl}.

\section{Background and Related Work}
\label{sec:related}
\smallsection{Receiver and power limits:} Adjacent-channel interference combines leakage from the transmitter with the limited selectivity of the victim receiver. CBRS phones are the weaker side in two respects: selectivity and transmit power. A CBRS (n48) phone only has to meet the selectivity requirement of bands below 2.7~GHz, which is 24~dB for a 40~MHz channel, compared with 33~dB for a C-band (n77) phone~\cite{ts38101}. CBRS rules also limit the transmit power of end-user devices to 23~dBm/10~MHz~\cite{part96}, compared with new limit of 33~dBm at any bandwidth for C-band phones~\cite{part27,fcc2646}.

\begin{figure}[t]
\centering
\includegraphics[width=\columnwidth]{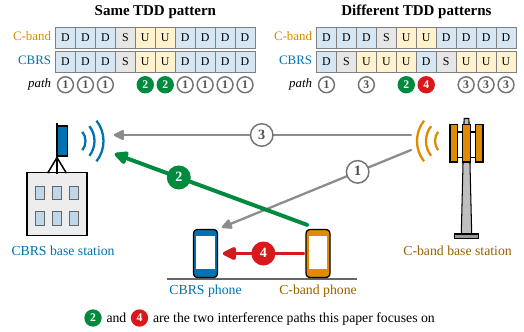}
\caption{Interference paths from C-band into CBRS, and the path that is active in each slot (D: downlink, U: uplink, S: special). With the same TDD pattern, only paths~1 and 2 occur. With different patterns, paths~3 and 4 are added. CBRS interferes with C-band in the same four ways.}
\label{fig:scen}
\vspace{-1em}
\end{figure}

\smallsection{TDD alignment:} The TDD patterns determine which devices interfere with each other (Fig.~\ref{fig:scen}). With aligned patterns, phones, or user equipment (UE), interfere with base stations (\uebs) and base stations with phones. With misaligned patterns, phones also interfere with phones (UE-to-UE) and base stations with base stations. None of this is new: 3GPP has studied the misaligned case as cross-link interference~\cite{tr38828}, and both the ITU-R~\cite{m2499} and an industry analysis of CBRS and C-band~\cite{twg4} point to synchronization as the main way to avoid it. Industry guidance for CBRS lists further mitigation techniques~\cite{ongofaq}.

\smallsection{Field measurements:} Our prior work found that an indoor LTE CBRS cell next to a C-band carrier kept as little as 40\% of its downlink throughput and C-band 57\% when devices were close together~\cite{rochman2023measurement}, and a study of a city-scale LTE CBRS network reported a 12~Mbps drop in median downlink throughput on the channel next to C-band~\cite{tusha}. Neither tested aligned TDD patterns. A field test of two private 5G networks separated by a 20~MHz guard band found that misaligned patterns reduced the uplink from 120 to 39~Mbps, while aligned patterns caused no loss~\cite{rs8nt18}. We extend these works in three ways: (i)~our \cln network is standalone 5G next to live commercial networks without a guard band, and it can run their TDD pattern, so we can test alignment directly; (ii)~we relate the losses to PHY metrics and RRC logs; and (iii)~we also study the base station as a victim and the lower band edge. Part of these results are currently being contributed to an industry report~\cite{tr0300}.

\section{Measurement Setup}
\label{sec:setup}
This section describes the site and networks, the TDD patterns, the devices, and the data processing used in all experiments.

\begin{figure}[t]
\centering
\includegraphics[width=\columnwidth]{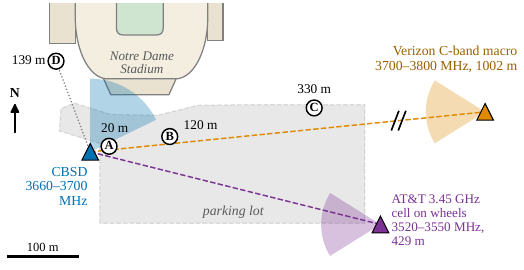}
\caption{Measurement site, with distances from the CBSD and antenna directions. The map is to scale, except that the C-band macro site is beyond the break. Beam widths are illustrative.}
\label{fig:geo}
\end{figure}

\smallsection{Site and networks:} Fig.~\ref{fig:geo} illustrates the measurement site, a large parking lot next to the Notre Dame football stadium, and Table~\ref{tab:net} lists the networks. The CBSD is mounted on top of a building at the western end of the lot. It transmits 37~dBm into a 15~dBi sector antenna at 3660--3700~MHz, directly below the C-band carrier of \vzw.
An \att cell on wheels in the same lot provides the 3.45~GHz carrier. The antennas of both commercial sites face west, toward the lot and the CBSD. The ground is mostly open, so most paths are line of sight. Because the \attandvzw sites are commercial networks outside our control, we cannot change their settings; we therefore vary only the CBSD and obtain the commercial network parameters using phone logs.

\begin{table}[t]
\caption{Network Configuration}
\label{tab:net}
\centering
\setlength{\tabcolsep}{4pt}
\begin{tabular}{llll}
\toprule
Parameter & \cln & C-band & 3.45~GHz \\
\midrule
Operator & Private network & \vzw & \att \\
Site type & Cat. B CBSD & Macro & Cell on wheels \\
Antenna height [m] & 6 & 32 & 10 \\
Transmit power [dBm] & 37 & 57$^a$ & 51$^a$ \\
Band / mode$^b$ & n48 / SA & n77 / SA & n77 / NSA \\
Carrier [MHz] & 3660--3700$^c$ & 3700--3800 & 3520--3550 \\
TDD pattern & Config-A or B & Config-A & Config-A \\
DL / UL layers$^d$ & 2 / 1 & 4 / 1 & 4 / 1 \\
Max. modulation$^d$ & 256-QAM & 256-QAM & 256-QAM \\
\bottomrule
\end{tabular}
\tabnote{$^a$Estimated from the reference signal power in the RRC logs, scaled to the carrier bandwidth. $^b$SA: standalone, NSA: non-standalone. $^c$Carriers centered at 3570 and 3630~MHz are used in \S\ref{sec:field}. $^d$Maximum for downlink (DL) and uplink (UL).}
\vspace{-1em}
\end{table}

\begin{figure}[t]
\centering
\includegraphics[width=\columnwidth]{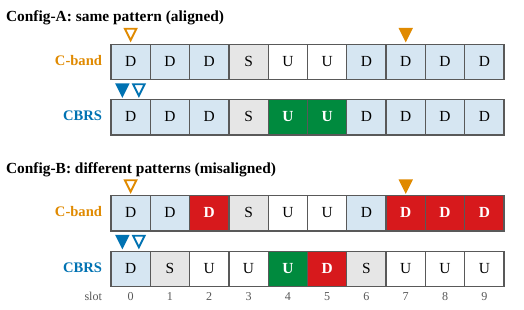}\\[1pt]
{\scriptsize\setlength{\tabcolsep}{2pt}\renewcommand{\arraystretch}{1.0}%
\begin{tabular}{@{}cl@{}}
\swatch{expdl} & \textcolor{expdl}{downlink slot exposed to the neighbor's uplink (UE-to-UE; \S\ref{sec:collapse})} \\
\swatch{expul} & \textcolor{expul}{\cln uplink slot exposed to the neighbor's uplink (near-far \uebs; \S\ref{sec:bs})} \\
\textcolor{cband}{$\blacktriangledown$}\textcolor{cbrs}{$\blacktriangledown$} & slot where the network measures interference (CSI-IM; \S\ref{sec:blind}) \\
\textcolor{cband}{$\triangledown$}\textcolor{cbrs}{$\triangledown$} & slot with the synchronization signal (gives SS-SINR) \\
\end{tabular}}
\caption{TDD patterns of both networks over 10 slots, or 5~ms (D: downlink, U: uplink, S: special). Each network configures its interference measurement (CSI-IM) in a single slot through RRC. Under Config-B, the \cln slot is clean and the C-band slot is exposed.}
\label{fig:slots}
\end{figure}

\smallsection{TDD patterns:} Both commercial networks use the same TDD pattern, which repeats every 10 slots (5~ms), and the CBSD is frame-synchronized to them. We compare two different CBSD patterns (Fig.~\ref{fig:slots}):
\begin{itemize}
\item \textbf{Config-A (aligned):} The CBSD copies the commercial pattern. This is the control condition.
\item \textbf{Config-B (misaligned):} The CBSD uses an uplink-heavy pattern, which suits a specific private networks use case. 
Counting the special slots, 14 of 48 \cln downlink symbols (29\%) are exposed to C-band uplink. In the other direction, 60\% of C-band downlink symbols are exposed to \cln uplink.
\end{itemize}

\begin{figure}[t]
\centering
\includegraphics[width=\columnwidth]{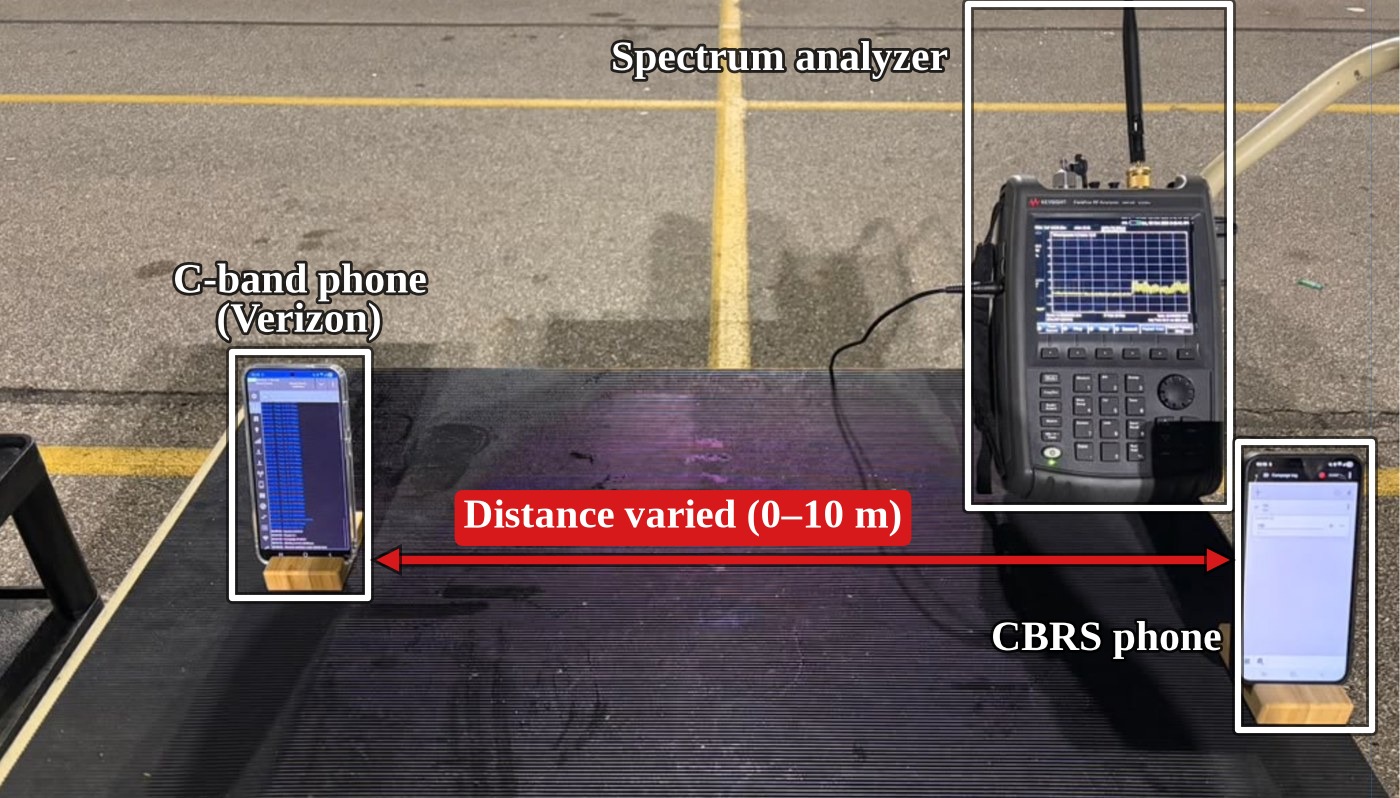}
\caption{Adjacent-phone test with separation, with the spectrum analyzer next to the \cln phone.}
\label{fig:setup}
\vspace{-1em}
\end{figure}

\smallsection{Devices:} We used a Samsung Galaxy S24+ on \cln and a Galaxy S25+ on C-band. Both ran Rohde \& Schwarz QualiPoc~\cite{qualipoc}, which generates full-buffer HTTP traffic and logs PHY metrics about every 500~ms, as well as all RRC signaling. In each run of 150--200~s, a phone was idle, downloading (\texttt{GET}: \textit{github.com}) or uploading (\texttt{PUT} to \textit{cloudflare.com}). A Keysight N9914B real-time spectrum analyzer next to the \cln phone recorded leakage (Fig.~\ref{fig:setup}).

\smallsection{Experiments:} Table~\ref{tab:data} lists all measurements that we took. Location~B, where both phones have good coverage, is the main test point. We report other locations where they add a different link condition.

\begin{table}[t]
\caption{Experiments}
\label{tab:data}
\centering
\begin{tabular}{lrl}
\toprule
Experiment & Runs & Section \\
\midrule
TDD pattern, adjacent phones & 130 & \S\ref{sec:collapse}, \S\ref{sec:blind} \\
Distance between phones, 0--10~m & 124 & \S\ref{sec:reach} \\
Blocked edge resource blocks & 30 & \S\ref{sec:reach} \\
Leakage spectrum & 14 & \S\ref{sec:reach} \\
CBSD as victim & 45 & \S\ref{sec:bs} \\
C-band transmit power survey & 29 & \S\ref{sec:reach} \\
Walks on game and non-game days & 12 & \S\ref{sec:field} \\
\bottomrule
\end{tabular}
\end{table}

\smallsection{Processing:} Throughput ramps up during about the first 2~s of each run, so we remove this part. For each condition, we report the median. Throughout the paper, the \emph{baseline} is the same link with the other phone idle. We report the share of the baseline throughput that a link \emph{kept}, computed before rounding.

\section{Loss Between Adjacent Phones}
\label{sec:collapse}
To understand how the TDD pattern affects two phones side by side (UE-to-UE interference, path~4 in Fig.~\ref{fig:scen}), we placed both phones \textbf{in contact/immediate to each other} at Location~B. One phone downloaded or uploaded, while the neighbor phone on the other network was either idle (baseline) or uploading.

\begin{figure}[t]
\centering
\includegraphics[width=\columnwidth]{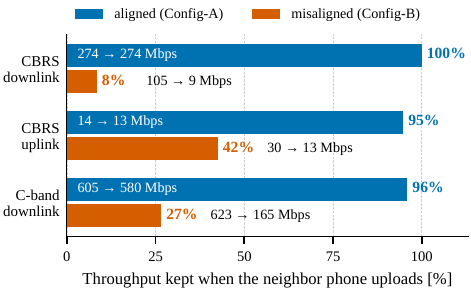}
\caption{Median throughput at Location~B without and with an upload on the neighbor phone, and the share that was kept. For \cln the neighbor is the C-band phone, and vice versa.}
\label{fig:collapse}
\vspace{-1em}
\end{figure}

\smallsection{Effect of the TDD pattern:} Fig.~\ref{fig:collapse} shows the result. With aligned patterns, all three links kept at least 95\% of their baseline throughput. With misaligned patterns, \cln downlink dropped from 105 to 9~Mbps and thus kept only 8\%. \cln uplink dropped from 30 to 13~Mbps and kept 42\%, and C-band downlink dropped from 623 to 165~Mbps and kept 27\%. The choice of a private TDD pattern therefore affects nearby commercial customers as well as the private network itself.

The other locations show the same contrast: with misaligned patterns, \cln downlink kept 14\% at Location~C and 7\% at Location~D. Two further observations stand out.

\smallsection{Strong \cln signal:} At Location~A, 20~m from the CBSD, the \cln reference signal received power (RSRP) was $-$57~dBm, at least 31~dB higher than at B, C and D. \cln downlink stayed at 118~Mbps with and without the C-band upload, even with misaligned patterns and the phones right next to each other. A sufficiently strong \cln link is therefore not affected.

\smallsection{C-band phone at its cell edge:} At Location~D, the C-band phone is at the edge of its own cell. There, even a C-band \emph{download} was harmful: \cln kept only 9\% of its downlink throughput (103 to 9~Mbps) with the phones in contact, and 65\% with the phones up to 0.8~m apart. At Locations~A, B and C however, it kept at least 89\% with the phones in contact. The RRC logs suggest a reason. A downloading phone still transmits acknowledgments on its uplink control channel (PUCCH). The C-band network configures PUCCH resources (\texttt{startingPRB}) in resource blocks (RBs) 0--5 of its carrier, and RB 0 starts only 0.95~MHz above the CBRS band. With weak coverage, the phone likely sends them at higher power (\S\ref{sec:reach}). A C-band phone at its cell edge can therefore harm a nearby \cln phone even when its user only downloads, and the newly doubled power limit for C-band phones would likely add this worse.

\section{Why the Loss Exceeds the Overlap}
\label{sec:blind}
In this section, we study why the loss is larger than the overlap. If only 29\% of overlapping downlink symbols were lost, \cln would still keep 71\% of its downlink, contrary to the 8\% it retained (Fig.~\ref{fig:collapse}). Likewise, C-band would keep 40\% but kept 27\%. Part of the loss therefore occurred in slots without any overlap. 

To explain this, we look at how each network measures interference. A phone reports channel state information (CSI), which tells the base station what data rate and how many MIMO layers the channel supports. The phone derives it from two resources that the network configures through RRC: a reference signal for the channel (CSI-RS) and an interference-measurement resource (CSI-IM), on which its own base station transmits nothing~\cite{elgendi2019interference}. We compare where each network places these resources (from RRC logs) with how each link responded (Table~\ref{tab:phy}).

\begin{table}[t]
\caption{Link Response to an Upload on the Neighbor Phone (Location~B, Misaligned Patterns, Medians)}
\label{tab:phy}
\centering
\begin{tabular}{lrrcrr}
\toprule
 & \multicolumn{2}{c}{\cln downlink} & & \multicolumn{2}{c}{C-band downlink} \\
Neighbor phone: & idle & uploads & & idle & uploads \\
\midrule
Throughput [Mbps] & 105 & \textbf{9} & & 623 & \textbf{165} \\
MCS index & 26 & \textbf{9} & & 24 & \textbf{14} \\
MIMO layers & 2.0 & 2.0 & & 2.0 & \textbf{1.3} \\
Slots used per 500~ms & 400 & \textbf{308} & & 800 & 799 \\
Block error rate & 6\% & 7\% & & 16\% & 15\% \\
Reported SS-SINR [dB] & 31 & 26 & & 11 & 12 \\
\bottomrule
\end{tabular}
\vspace{-1em}
\end{table}

\smallsection{\cln measures in an unexposed slot:} The \cln network places both CSI-RS and CSI-IM resources in slot~0, where both networks are in downlink (Fig.~\ref{fig:slots}). The synchronization signal, from which the phone reports its signal-to-interference-plus-noise ratio (SS-SINR), is also in slot~0. This is the same for Config-A and Config-B. The exposed slot, where C-band uplink overlaps \cln downlink, is slot~5. The \cln phone therefore never measures the interference.

Table~\ref{tab:phy} shows the matching response. \cln kept only 8\% of its throughput, but SS-SINR fell only from 31 to 26~dB, which still describes a good channel. The modulation and coding scheme (MCS) index fell from 26 to 9, and the number of used slots from 400 to 308. This suggests that the base station learned about the interference mainly from failed transmissions and, unable to tell which slots were exposed, reduced its rate for all of them.

\smallsection{C-band measures in an exposed slot:} The RRC logs show that The C-band network places CSI-RS and CSI-IM resources in slot~7, which \cln uplink always overlaps under Config-B (Fig.~\ref{fig:slots}). The C-band phone therefore measures the worst case, and the network possibly applies it to unexposed slots as well. The response in Table~\ref{tab:phy} is consistent with this: C-band kept all of its slots at an unchanged block error rate and reduced only the MCS and the number of MIMO layers. 

\smallsection{\cln uplink loss:} Fig.~\ref{fig:collapse} also shows that \cln uplink kept only 42\% of its throughput. Interference at the CBSD is an unlikely reason, because a C-band phone at Location~B does not affect the CBSD (\S\ref{sec:bs}). Instead, the \cln phone used only 292 uplink slots per 500~ms, compared with 500 in the baseline, at similar power and with the same RB allocation. This suggests that uplink grants, which the phone must first decode in the downlink, were lost. An uplink-heavy pattern can therefore lose the uplink capacity it was chosen for.

\smallsection{Limits and possible remedy:} The RRC logs contain the CSI configuration but not the phone's reports, so this explanation is consistent with our data but not proven by it. The logs do show that neither network can distinguish exposed from unexposed slots. A possible fix needs no new hardware: configure CSI-IM resources in both exposed and unexposed slot, which 5G allows, and adapt the rate separately for each. We will test this on our \cln network in future work (\S\ref{sec:concl}).

\section{Distance, Transmit Power and Guard Band}
\label{sec:reach}
In this section, we study three factors that determine how severe the interference between phones is under misaligned patterns:
\begin{itemize}
\item \textbf{Distance (\S\ref{sec:dist}):} how far the interference reaches.
\item \textbf{Transmit power (\S\ref{sec:power}):} what changes when the C-band phone transmits at higher power.
\item \textbf{Guard band (\S\ref{sec:guard}):} whether unused edge RBs reduce the interference.
\end{itemize}

\subsection{Distance Between Phones}
\label{sec:dist}
To measure the reach, we moved the uploading C-band phone away from the \cln phone at Location~B.

\begin{figure}[t]
\centering
\includegraphics[width=\columnwidth]{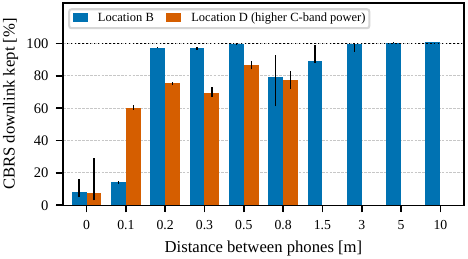}
\caption{\cln downlink with misaligned patterns \vs distance to the uploading C-band phone. Location~D is discussed in \S\ref{sec:power}. Vertical bars show the range of runs.}
\label{fig:sep}
\vspace{-1em}
\end{figure}

Fig.~\ref{fig:sep} shows that \cln kept 8\% of its throughput at 0~m and 14\% at 0.1~m, but at least 97\% at 0.2--0.5~m. The results varied more at 0.8~m, where single runs kept 61--93\%, possibly because of varying network conditions. From 3~m, there was no measurable loss. Severe interference between phones is therefore limited to phones that were placed next to each other.

\subsection{Higher C-band Transmit Power}
\label{sec:power}
The higher power limit for C-band phones~\cite{fcc2646} raises the question of what more power does to a \cln phone. To study this, we repeated the distance test at Location~D. As Table~\ref{tab:power} shows, the \cln link is nearly the same there, but the C-band phone is at the edge of its own cell and therefore transmits at higher power.

\begin{table}[t]
\caption{Effect of Higher C-band Transmit Power (Misaligned Patterns, Medians)}
\label{tab:power}
\centering
\begin{tabular}{lrr}
\toprule
 & Location~B & Location~D \\
\midrule
\cln RSRP [dBm] & $-$89 & $-$90 \\
\cln downlink baseline [Mbps] & 105 & 103 \\
C-band RSRP [dBm] & $-$83 & $-$106 \\
C-band transmit power [dBm] & 22.5 & \textbf{24.3--25.7} \\
C-band power density [dBm/MHz] & 3 & \textbf{11--12} \\
\midrule
\multicolumn{3}{l}{\emph{\cln downlink kept during the C-band upload}} \\
Phones in contact (0~m) & 8\% & 7\% \\
0.1--0.8~m apart & 93\% & \textbf{75\%} \\
More than 1~m apart & 100\% & -- \\
\bottomrule
\end{tabular}
\end{table}

With the phones in contact, \cln lost nearly all of its throughput at both, so more power made no visible difference. Fig.~\ref{fig:sep} shows that the difference appeared once the phones were apart: at 0.1--0.8~m, \cln kept 93\% at Location~B but only 75\% at Location~D. This suggests that higher power extends the reach of the interference.

Location~D shows more than the effect of 2--3~dB of increased power. The C-band phone also used only about 60~RBs instead of 264, so its power density was about 9~dB higher. This is also in line with the observation that the network usually requests more power than the phone can provide during the transmit power control procedure: in our survey across the lot, the requested power, as we estimate it, exceeded the maximum 26~dBm limit that the phone reached in 99\% of the samples. It also exceeded the new 2~W limit (33~dBm) in 84\% of the samples. When phones that support this newer limit reach the market, they would therefore likely transmit at it for most of their uploads at this site, unless the network applies stricter power control.

\subsection{Guard Band}
\label{sec:guard}
Our \cln deployment is capable of creating its own guard band by leaving the edge of the carrier unused for data channels. To test this, we blocked the top 12 of 104 data RBs (4.3~MHz) at Location~B.

\begin{table}[t]
\caption{\cln Downlink With and Without Blocked Edge RBs (Share of the 105~Mbps Baseline)}
\label{tab:mute}
\centering
\begin{tabular}{lrr}
\toprule
C-band phone & All RBs [Mbps] & Edge blocked [Mbps] \\
\midrule
Baseline: idle & 105 (100\%) & 93 (89\%) \\
Uploads at 0~m & 9 (8\%) & 29 (27\%) \\
Uploads at 0.1~m & 15 (14\%) & 40 (38\%) \\
Uploads at 3~m & 105 (100\%) & 93 (88\%) \\
\bottomrule
\end{tabular}
\vspace{-1em}
\end{table}

Table~\ref{tab:mute} shows that blocking raised the throughput from 9 to 29~Mbps with the phones in contact and from 15 to 40~Mbps at 0.1~m. This is still only 27\% and 38\% of the baseline. Without interference, blocking reduced the throughput to 89\%.

\begin{figure}[t]
\centering
\includegraphics[width=\columnwidth]{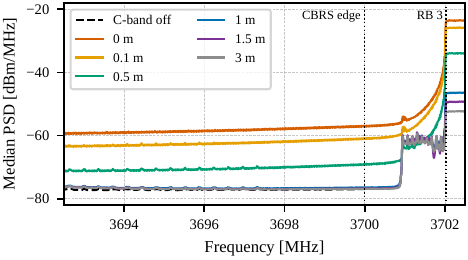}
\caption{Median power spectral density (PSD) at the band edge at Location~B with the \cln carrier off, for several distances to the C-band phone.}
\label{fig:leak}
\end{figure}

Fig.~\ref{fig:leak} captures median power spectral density from a spectrum analyzer in place of the CBRS phone, and it suggests why blocking helps so little. For phones up to 0.5~m apart, the C-band leakage below 3700~MHz was about 35~dB below the C-band signal and nearly flat, falling by only 2~dB over 7~MHz. A guard band of this size is therefore a partial remedy at very short range and a net loss otherwise.

\section{Near-Far Interference at the CBSD}
\label{sec:bs}
In this section, we study the CBSD as the victim (\uebs interference, path~2 in Fig.~\ref{fig:scen}). Aligned patterns largely remove the interference between phones, but they also place every C-band uplink slot in a slot where the CBSD receives. This creates a near-far problem: the CBSD receives a distant \cln phone while a C-band phone transmits close by, whose leakage into the \cln channel can exceed the \cln uplink.

\subsection{Effect of One C-band Phone}
We placed the \cln phone at the cell edge (Location~C, 330~m), where its signal at the CBSD is weak, and the uploading C-band phone either 20~m from the CBSD (Location~A) or 120~m away (Location~B).

\begin{figure}[t]
\centering
\includegraphics[width=\columnwidth]{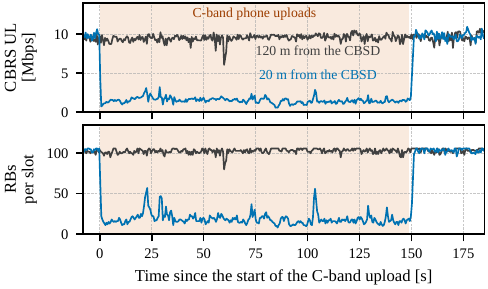}
\caption{Two runs with aligned patterns, with the C-band phone 20~m and 120~m from the CBSD. The \cln phone is 330~m from the CBSD and uploads (UL) throughout. Shading marks the C-band upload.}
\label{fig:nf}
\vspace{-1em}
\end{figure}

Fig.~\ref{fig:nf} shows two runs with \emph{aligned} patterns. With the C-band phone at 20~m, \cln uplink fell within about 2~s of the start of the C-band upload and recovered within seconds of its end. At 120~m, it did not change. Table~\ref{tab:nf} lists the medians over all runs: the C-band phone at 20~m reduced \cln uplink from 9.7 to 1.6~Mbps, 16\% of its baseline, while at 120~m it had no measurable effect. One C-band phone close to the CBSD is therefore enough to degrade a cell-edge uplink, even with aligned patterns.

\subsection{Link Budget}
\label{sec:budget}
\begin{figure}[t]
\centering
\includegraphics[width=\columnwidth]{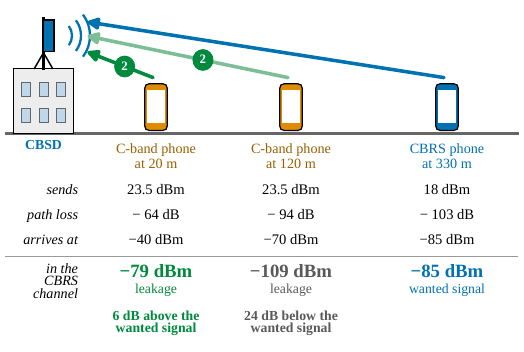}
\caption{Estimated power at the CBSD (path loss is subtracted, hence the minus sign). The leakage from a C-band phone at 20~m is stronger than the signal of the \cln phone at 330~m.}
\label{fig:budget}
\end{figure}

To explain when this loss occurs, we compared the power that arrives at the CBSD from each phone. Fig.~\ref{fig:budget} follows this power step by step. The path loss is the power lost on the way to the CBSD.

\smallsection{\cln phone:} At 330~m, it is far from the CBSD. It loses 103~dB on the way and arrives at only $-$85~dBm.

\smallsection{C-band phone:} At 20~m, it loses only 64~dB and arrives at $-$40~dBm, or about $-$60~dBm/MHz. Its leakage takes the same path but is 35~dB weaker (\S\ref{sec:guard}, Fig.~\ref{fig:leak}), so about $-$95~dBm/MHz reaches the \cln channel, or $-$79~dBm in total if it is flat across the 40~MHz channel (\S\ref{sec:limits}). The leakage is thus 6~dB \emph{above} the signal of the \cln phone. At 120~m, we estimate it to be 24~dB \emph{below}.

\begin{table}[t]
\caption{Uplink of a \cln Phone at 330~m (Share of the Baseline)}
\label{tab:nf}
\centering
\setlength{\tabcolsep}{4pt}
\begin{tabular}{llrr}
\toprule
 & Leakage relative & & \\
 & to \cln signal & \multicolumn{2}{c}{\textbf{\cln uplink [Mbps]}} \\
C-band phone & (\S\ref{sec:budget}) & Aligned & Misaligned \\
\midrule
Baseline: idle & No leakage & 9.7 (100\%) & 33.8 (100\%) \\
Uploads at 120~m & 24~dB below & 9.6 (99\%) & 35.1 (104\%) \\
Uploads at 20~m & 6~dB above & \textbf{1.6 (16\%)} & 25.1 (74\%) \\
\bottomrule
\end{tabular}
\vspace{-1em}
\end{table}

This estimate agrees with Table~\ref{tab:nf}: \cln kept its full uplink when the leakage was far below its signal, and lost uplink when the leakage was stronger. With misaligned patterns, \cln kept 74\% instead of 16\%, likely because only 21\% of its uplink symbols are exposed. These results demonstrates that while pattern alignment protects the phones, it exposes the CBSD to near-far interference.

\subsection{Response of the CBSD}
We next compare this response with the other PHY metrics. In the aligned case (where every uplink slot is exposed) at 20~m, the CBSD reduced the MCS index slightly from 10.5 to 8.6, but cut the allocation from 104 to 19~RBs (Fig.~\ref{fig:nf}). Because the \cln phone was already at its highest observed power limit of 18~dBm, fewer RBs raised its power density by 7~dB. This suggests that the CBSD does detect this interference (please note that here the CBSD measures uplink interference, which is different from downlink in \S\ref{sec:blind}).

However, this response cannot close the gap. The C-band phone is not only closer to the CBSD, it also transmits more power: 23.5~dBm compared with 18~dBm for the \cln phone (Fig.~\ref{fig:budget}). The new power limit for C-band phones would widen this gap and likely worsen the loss. Reducing the loss therefore requires either less leakage from C-band phones or a much stronger \cln link.

\subsection{Critical Distance}
\label{sec:close}
The C-band phone caused a loss at 20~m but not at 120~m, so we used the link budget to estimate where the loss begins. For the leakage of the C-band phone to equal the signal of the \cln phone at 330~m, the path loss from the C-band phone to the CBSD must be about 70~dB. In our walking measurements, 99\% of the samples with a path loss this low were within 35~m of the CBSD.

At 2~W (33~dBm), the same estimate gives 79~dB, and 99\% of such samples were within 70~m. We had no 2~W phone, so this estimate assumes that the leakage grows with the transmit power. The critical distance is therefore about 35~m today and would be about 70~m at 2~W.

\subsection{Effect of the C-band Base Station}
\label{sec:cbandbs}
Finally, we checked whether the C-band base station itself interferes with the CBSD (path~3 in Fig.~\ref{fig:scen}). This path is active only with misaligned patterns, where the C-band downlink overlaps 74\% of \cln uplink symbols. During a download on the C-band phone, \cln kept at least 98\% of its uplink. The C-band base station therefore caused no consistent loss, even with its antenna oriented towards the CBSD from 1002~m. A likely reason is that a base station leaks far less into the adjacent channel than a phone, because its transmitter is better filtered.

\section{Coverage at the 3550~MHz Edge}
\label{sec:field}
To find out whether adjacent-channel effects matter in normal operation, with many users and no controlled placement, we walked the \cln phone through the lot on a football game day (higher crowd density) and on a non-game day, alternating 10~s downlink and uplink tests under Config-B. We walked each day on two carriers:
\begin{itemize}
\item \textbf{Edge carrier (3570~MHz):} It touches the 3.45~GHz carrier at 3550~MHz.
\item \textbf{Control carrier (3630~MHz):} It is at least 50~MHz from both commercial carriers.
\end{itemize}
Both have the same footprint: on shared 20~m squares, their median RSRP differed by less than 1~dB. We therefore compare the days and the carriers at equal RSRP, taking the median RSRP during each test.

\begin{table}[t]
\caption{\cln Walks: Throughput of Completed Tests at Weak Signal (RSRP $-$110 to $-$100~dBm, Medians)}
\label{tab:game}
\centering
\begin{tabular}{llrr}
\toprule
Carrier & Day & Downlink [Mbps] & Uplink [Mbps] \\
\midrule
Control & Non-game & 26.6 & 2.9 \\
Control & Game & 26.9 & 2.0 \\
Edge & Non-game & 27.1 & \textbf{0.7} \\
Edge & Game & 29.0 & \textbf{0.4} \\
\bottomrule
\end{tabular}
\end{table}

\subsection{Downlink: the \cln Phone as the Victim}
Table~\ref{tab:game} shows no effect on the downlink. At weak signal, where interference would matter most, completed downlink tests reached 27--29~Mbps on both carriers and on both days. Neither the crowd nor the band edge therefore affected the \cln phone, which agrees with the short range in Fig.~\ref{fig:sep}.

\subsection{Uplink: the CBSD as the Victim}
Table~\ref{tab:game} shows two effects on the uplink.

\smallsection{Effect of the crowd:} On the game day, uplink throughput at equal RSRP was 30--40\% lower on both carriers, for example 2.0 compared with 2.9~Mbps on the control carrier. The control carrier is at least 50~MHz from both commercial carriers, so leakage from commercial phones does not explain this loss. Its cause remains open.

\begin{figure}[t]
\centering
\includegraphics[width=\columnwidth]{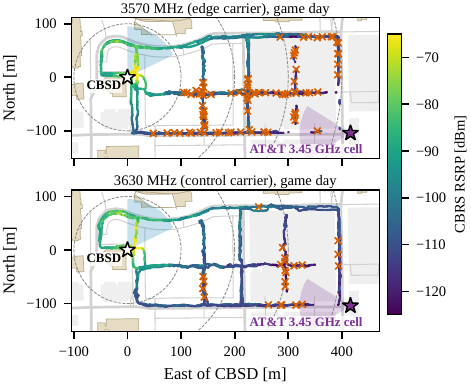}
\caption{Game-day walks: RSRP and failed downlink tests (crosses). The shaded sectors show the antenna directions, and the circles are 100~m apart. Map data \copyright\ OpenStreetMap contributors.}
\label{fig:walk}
\vspace{-1em}
\end{figure}

\begin{figure}[t]
\centering
\includegraphics[width=\columnwidth]{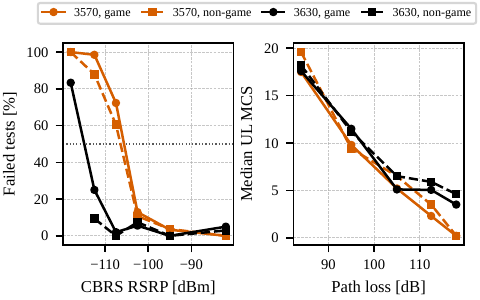}
\caption{Left: share of failed tests \vs RSRP; the dotted line marks 50\%. Right: median uplink MCS index \vs path loss for completed tests.}
\label{fig:fail}
\vspace{-1em}
\end{figure}

\smallsection{Effect of the band edge:} The edge carrier lost far more, on both days. At equal RSRP, its uplink reached a quarter of the throughput of the control carrier: 0.7 compared with 2.9~Mbps on the non-game day. Fig.~\ref{fig:fail} (right) shows the same in the MCS: above 115~dB of path loss, the median uplink MCS index was 0.2 on the edge carrier and 3.5--4.6 on the control carrier.

Many tests on the edge carrier also failed (Fig.~\ref{fig:walk}). Fig.~\ref{fig:fail} (left) shows that half of the tests failed at $-$115.5~dBm on the control carrier, and at $-$105.7~dBm on the edge carrier on both days. The edge carrier therefore lost about 10~dB of coverage. Completed tests alone hide this loss, because failed tests are not counted: over the whole walk, the edge carrier even had the higher median downlink (60 compared with 44~Mbps on the non-game day).

\smallsection{Possible cause:} Only the uplink was lower at equal RSRP, which points to interference at the CBSD rather than at the phone. The loss was also present without a crowd, so so \uebs interference from commercial phones is an unlikely source. The downlink of the 3.45~GHz cell is a plausible one: its antenna faces the CBSD from 429~m, and it overlaps 74\% of \cln uplink symbols. The C-band macro site, which showed no consistent effect (\S\ref{sec:cbandbs}), is more than twice as far. We cannot confirm the cause, because the two carriers use different cell identities, so a difference in the CBSD receiver remains possible, and because we have no test with aligned patterns at this edge.

In normal operation, \cln downlink was therefore unaffected, while \cln uplink lost throughput with the crowd and about 10~dB of coverage at the band edge.

\section{Discussion}
\label{sec:disc}
This section summarizes what the results imply, how they compare with prior work, and where they are limited.

\subsection{Implications}
\begin{itemize}
\item \textbf{Operators of private networks:} Wherever CBRS and commercial phones are used close to each other, aligning the TDD pattern avoids the loss between phones. This, however, defeats the purpose of a separate TDD slot pattern chosen for higher uplink demand. The CBSD is also better placed more than about 35~m from areas with C-band phone use, such as public gathering spots, and about 70~m once 2~W phones arrive. Finally, before an edge channel is used, it is worth testing for uplink failures at the cell edge, in addition to RSRP and the throughput of completed tests.
\item \textbf{Equipment vendors and standards:} Configuring CSI-IM resources in exposed slots as well as unexposed ones would let the base station adapt the rate for each. Near-far interference needs a different solution, such as C-band phones with less leakage or a way for the commercial network to lower the power of phones near a CBSD.
\item \textbf{Regulators:} The reported losses occurred with phones on the market today, which transmit at or below 26~dBm. At 2~W, our budget suggests that the distance within which one phone can degrade the cell edge would grow from about 35~m to about 70~m.
\end{itemize}

\subsection{Comparison With Prior Work}
\cln downlink kept 8\% in our tests, compared with 40\% for an LTE CBRS cell~\cite{rochman2023measurement} in our prior work. This could be due to differences in phone distance, TDD overlap or scheduling, which our data cannot separate. Both studies however agree that the loss is mutual.

\subsection{Limitations}
\label{sec:limits}
\begin{itemize}
\item \textbf{Scope:} We studied one site, one CBSD model and one phone model per network. The absolute values may therefore differ elsewhere.
\item \textbf{Phone orientation:} We did not vary it, and it may add to the spread at short range; we therefore report the range of runs.
\item \textbf{Near-far budget:} Leakage was measured next to the phone and only within 7.5~MHz of the band edge; we assume that it is flat across the \cln channel. The path loss of the C-band phone was taken from a \cln phone at the same location. The budget is therefore an estimate, which we checked against measured uplink.
\item \textbf{Scheduling:} The logs do not contain the allocation in each slot. We therefore cannot compare exposed and unexposed slots directly.
\end{itemize}

\section{Conclusion}
\label{sec:concl}
We measured the interference between a private 5G \cln network and live commercial 5G networks in the adjacent bands. The measurements show that misaligned TDD patterns reduced \cln downlink between adjacent phones from 105 to 9~Mbps and C-band downlink from 623 to 165~Mbps, while aligned patterns kept at least 95\% of both. RRC logs reveal that each network measured interference in a single slot, which suggests why \cln kept only 8\% of its downlink although only 29\% of it was exposed. The interference mostly ended within 0.2~m, but reached further when the C-band phone transmitted at higher power, and a self-made guard band recovered only part of the loss. Meanwhile, aligned patterns did not protect the CBSD: one C-band phone 20~m away left a cell edge phone with 16\% of its uplink. Finally, a carrier at the 3550~MHz edge lost about 10~dB of coverage, which appeared only when failed tests were counted. Aligned TDD patterns therefore protect adjacent phones but are not sufficient for coexistence at the CBRS band edges. 

Our next steps target the exposed slots. On our \cln network, we will assign multiple slots for interference measurements (CSI-IM) and set the MCS by hand: lower on exposed slots and high on unexposed ones. Slot-level logs from Accuver XCAL will let us compare the two directly. Beyond CBRS, commercial operators today run a common TDD pattern, so the cost of a single misaligned network in contiguous TDD spectrum remains unmeasured. We plan to measure it. The question will only grow with 6G, where uplink demand is expected to push networks toward different patterns in bands that must coexist without guard bands.

\section*{Acknowledgment}
We thank Shashank Misra, Principal Engineer at Celona, for his technical support with the \cln network. The authors used Claude (Anthropic) to refine figures and to rephrase text for better readability, and take full responsibility for all content.

\bibliographystyle{IEEEtran}
\bibliography{ref}

@inproceedings{rochman2023measurement,
  title={A measurement study of the impact of adjacent channel interference between {C}-band and {CBRS}},
  author={Rochman, Muhammad Iqbal and Sathya, Vanlin and Payne, Bill and Yavuz, Mehmet and Ghosh, Monisha},
  booktitle={2023 IEEE 34th Annual International Symposium on Personal, Indoor and Mobile Radio Communications (PIMRC)},
  pages={1--7},
  year={2023},
  organization={IEEE}
}

@misc{fcc2646,
  author={{Federal Communications Commission}},
  title={Upper {C}-band (3.98--4.2 {GHz}); {Expanding} flexible use of the 3.7 to 4.2 {GHz} band},
  howpublished={Report and Order, FCC 26-46, GN Docket Nos. 25-59 and 18-122},
  month=jul, year={2026}
}

@misc{petition,
  author={{AT\&T}},
  title={Petition for rulemaking to increase client power in the 3.45--3.55 {GHz} band},
  howpublished={Filed with the Federal Communications Commission. \url{https://www.fcc.gov/ecfs/document/26110077004/1}},
  month=sep, year={2026}
}

@misc{twg4,
  author={{C-Band Multi-Stakeholder Group, Technical Working Group 4}},
  title={{5G/CBRS} coexistence},
  howpublished={Report submitted to the FCC, GN Docket No. 18-122. \url{https://www.fcc.gov/ecfs/document/1012676927498/1}},
  month=oct, year={2020}
}

@misc{part96,
  title={{Citizens Broadband Radio Service}},
  howpublished={47 CFR Part 96}
}

@misc{part27,
  title={{Miscellaneous Wireless Communications Services}},
  howpublished={47 CFR Part 27, \S\S 27.50 and 27.53}
}

@misc{ts38101,
  author={{3GPP}},
  title={{NR}; {User Equipment} ({UE}) radio transmission and reception; {Part 1: Range 1 Standalone}},
  howpublished={TS 38.101-1, V18.7.0}
}

@misc{tr38828,
  author={{3GPP}},
  title={{Cross Link Interference} ({CLI}) handling and {Remote Interference Management} ({RIM}) for {NR}},
  howpublished={TR 38.828}
}

@misc{m2499,
  author={{ITU-R}},
  title={Synchronization of {IMT-2020} {Time Division Duplex} networks},
  howpublished={Report ITU-R M.2499-0},
  month=dec, year={2021}
}

@article{tusha,
  title={A comprehensive analysis of secondary coexistence in a real-world {CBRS} deployment},
  author={Tusha, Armed and Do{\u{g}}an-Tusha, Seda and Palathinkal, Joshua Roy and Nasiri, Hossein and Rochman, Muhammad Iqbal and McGuire, Patrick and Ghosh, Monisha},
  journal={IEEE Transactions on Cognitive Communications and Networking},
  volume={11},
  number={3},
  pages={1397--1409},
  year={2025},
  publisher={IEEE}
}

@misc{ongofaq,
  author={{OnGo Alliance}},
  title={{C}-band and {CBRS} frequently asked questions},
  howpublished={OnGo-TS-2003, V5.0.0},
  month=dec, year={2023}
}

@misc{tr0300,
  author={{OnGo Alliance}},
  title={{C}-band and {CBRS} coexistence},
  howpublished={TR-0300, draft V0.8},
  month=dec, year={2026}
}

@misc{rs8nt18,
  author={P. Busch and A. Hecker and D. Stachorra},
  title={Performance degradation due to asynchronous {5G} networks},
  howpublished={Rohde \& Schwarz Educational Note 8NT18. \url{https://www.rohde-schwarz.com/appnote/8NT18}},
  month=sep, year={2024}
}

@misc{qualipoc,
  author={{Rohde \& Schwarz}},
  title={{QualiPoc} {Android}: Smartphone-based {RF} optimization and service quality assessment},
  howpublished={Product page. \url{https://www.rohde-schwarz.com/ca/_63493-55430.html}},
  year={2026},
  note={Accessed: Dec. 19, 2026}
}

@inproceedings{elgendi2019interference,
  title={Interference measurement methods in {5G} {NR}: Principles and performance},
  author={Elgendi, Hesham and M{\"a}enp{\"a}{\"a}, Mikko and Levanen, Toni and Ihalainen, Tero and Nielsen, Sari and Valkama, Mikko},
  booktitle={2019 16th International Symposium on Wireless Communication Systems (ISWCS)},
  pages={233--238},
  year={2019},
  organization={IEEE}
}

\end{document}